%% file: manuscript.tex
\documentclass[pdflatex,sn-mathphys-num]{sn-jnl}
\usepackage[T1]{fontenc}
\usepackage[utf8]{inputenc}
\usepackage{amsmath,amssymb,amsfonts}
\usepackage{graphicx}
\usepackage{booktabs,array}
\usepackage{xurl}
\hypersetup{hypertexnames=false,pdftitle={Search, Sources and Facts: What Drives an LLM's Car-Brand Recommendations in Poland and Estonia},pdfauthor={Dmitrij Żatuchin}}
\makeatletter\@secpenalty=0\makeatother 
\begin{document}

\title[Search, Sources and Facts in LLM Car Recommendations]{Search, Sources and Facts: What Drives an LLM's Car-Brand Recommendations in Poland and Estonia}

\author*[1]{\fnm{Dmitrij} \sur{\.Zatuchin}}\email{dmitrij@rankfor.ai}
\affil*[1]{\orgname{Rankfor.AI Sp. z o.o.}, \orgaddress{\city{Wroc\l{}aw}, \country{Poland}}}

\abstract{Chinese car brands are gaining share in European markets, and buyers ask AI assistants which car to choose. We asked Gemini 4 Hydrogen how Chinese newcomers and established brands fare in its recommendations for buyers in Poland and Estonia, and what moves those recommendations: the brand name, the source of the evidence or the facts in it. We collected 796 answers to 48 buyer questions in Polish, Estonian and English, with search on and off. For Polish questions about Poland, Chinese brands made up 13.5\% of the Chinese and established brands named per answer, averaged over questions, without search, close to their 13.4\% share of new-car registrations to October 2026, and 23.0\% with search. Across all questions the Chinese share was 10.8\% without search and 16.3\% with it, a rise of 5.5 percentage points (95\% interval 2.9 to 8.4) that held with any one make left out. For Estonia it was 7.1\% and 9.0\%, 1.9 and 2.4 times the 3.7\% registration share. Question language had no measurable effect. Two model adjudicators put the brand matcher's precision at 99.7\% to 100\% and its recall at 99.5\%. In 1,152 prompts that gave the evidence directly, a better value of one fact raised the target car's choice rate by 94 to 100 percentage points over a worse value, and a Chinese car priced 10\% below an otherwise identical established car was chosen every time. With identical facts, real names and a stated Chinese origin had small or no effects, while the model chose the first-listed car in 378 of 384 answers. A car attributed to a known national media outlet beat cars attributed to an anonymous blog in all 192 source prompts, in any position. The data come from one model, two markets and one 69-minute collection run. For this model, most of the Chinese brands' visibility was present without search, search added about 5.5 points, and when the evidence was controlled, its facts decided the choice.}


\maketitle

\section{Introduction}\label{sec:intro}

Chinese car makers such as MG, BYD, Chery and Jaecoo have entered European markets quickly. In Poland they took 13.4\% of new passenger-car registrations among the brands we tracked from January to October 2026; in Estonia, 3.7\%. At the same time, buyers ask AI assistants for advice before they visit a dealer. When an assistant recommends cars, its answer can reflect three things: what the model learned about each brand in training, the web pages it retrieves when it searches, and the specific facts placed in front of it. For an importer, these call for different work: building a brand name, earning coverage in the sources the model trusts, or getting the right specifications onto the pages it reads.

We separated these three influences for one model, Gemini 4 Hydrogen, in two markets with different Chinese-brand penetration. Live buyer questions, asked with and without search, measure the outcome a buyer sees. Controlled prompts, in which the evidence is supplied and one element changes at a time, measure how much the name, the stated origin, the source label and the facts each move the choice.

The main findings are as follows. For Polish questions about Poland, the Chinese share of the brands named without search (13.5\%) was close to the Chinese share of registrations (13.4\%), and search raised it to 23.0\%. Across all questions, two thirds of the Chinese share seen with search was already present without it; search added 5.5 points. In Estonia the model named Chinese brands at about twice their registration share without search and about two and a half times with it. When facts differed, facts decided. When facts were identical, the brand name and a ``made in China'' label made little or no difference, within a limit set by the model's strong preference for the first-listed car. A car attributed to a known national media outlet beat cars attributed to an anonymous blog in every source prompt. The earlier-listed of the two outlets in a prompt usually won, so the study cannot rank the outlets against each other.

\section{Background and research questions}\label{sec:related}

An AI assistant that recommends cars acts as an interactive decision aid: it screens the alternatives a buyer goes on to compare, and such aids change consideration sets and choices in online shopping \cite{haubl2000decisionaids}. Without search, what a model names draws on what it learned in training, and its accuracy on a fact rises with the number of pretraining documents about it \cite{kandpal2023longtail}. Less popular entities are recalled less well without retrieval, and retrieval helps them most \cite{mallen2023trust,lewis2020rag}. Chinese makes that entered Europe from 2019 onwards are such newcomers, which makes search a likely route to their visibility and their registration share a natural reference.

\begin{quote}
\textbf{RQ1.} What share of the recommended makes do Chinese newcomers receive, with and without search, and how does it compare with their share of registrations?
\end{quote}

The language of a question can select the market whose brands an answer names \cite{zatuchin2026market}, and automated sentiment scores of LLM answers depend on the query language \cite{zatuchin2026querylanguage}. Pairing Polish and English questions about Poland, and Estonian and English questions about Estonia, holds the market fixed while the language changes.

\begin{quote}
\textbf{RQ2.} Within one market, does the language of the question change the Chinese share?
\end{quote}

Country of origin is one of the most studied cues in consumer research. Meta-analyses found that a product's origin affects quality perceptions and purchase intentions, with effects that vary by product category and by how much other information is available \cite{peterson1995coo,verlegh1999coo}. LLMs can prefer some brands over others: Kamruzzaman et al.\ found that models associate global brands with positive attributes and show country-of-origin effects that can raise preference for local brands \cite{kamruzzaman2024brandbias}. Models are also sensitive to the order of options and to position in long contexts \cite{pezeshkpour2023order,liu2023lost}, and model judges favour particular positions when comparing answers \cite{zheng2023judging}, so any name or origin effect has to be measured with positions rotated.

\begin{quote}
\textbf{RQ3.} With identical facts, do real brand names and a stated country of origin change which car the model recommends?
\end{quote}

Source credibility has a similarly long history: the same message is judged more persuasive when attributed to a more credible source \cite{hovland1951credibility}. When retrieved or supplied evidence conflicts with what a model learned in training, models often follow the evidence, and how often depends on how strong the prior is and how plausible the evidence looks \cite{xie2023chameleon,wu2024clasheval}. Work on generative engine optimisation shows that changes to source content can change its visibility in generated answers \cite{aggarwal2023geo}.

\begin{quote}
\textbf{RQ4.} When the evidence is supplied, do its facts and the label of its source change the choice and which document the answer uses?
\end{quote}

The questions are exploratory. Under them sit six primary tests fixed before collection (Table~\ref{tab:hyp}): H1 answers RQ1, H5a and H5b answer RQ2, H2 and H3 answer RQ3, and H4 answers RQ4, with the fact swap as a positive control. Our earlier studies measured brand inclusion and concentration in LLM recommendations across five industries and three systems \cite{zatuchin2026consideration}, proposed a protocol for repeated-query auditing of brand recommendations \cite{zatuchin2026dice}, and measured how much of a collected set of brands and sources repeated answers recover \cite{zatuchin2026discovery}. The present study applies the repeated-query and accumulation methods to one category in two markets and adds controlled tests of name, origin, source and facts.

\section{Study design}\label{sec:design}

All tests were fixed before collection of the answers they evaluate. They were not externally preregistered.

\subsection{Model, markets and brands}

Gemini 4 Hydrogen is the model Google brought to Search on 12 November 2026 \cite{google2026hydrogen}. All 1,952 requests named \texttt{gemini-4-hydrogen}, and every response reported that model version. The study's Python collector sent them to the \texttt{generateContent} endpoint of the Gemini API in one run of 69 minutes on 16 November 2026 (Estonian time), with low thinking effort, temperature 1.0, a maximum of 8,192 output tokens and no retries. It logged times, model versions, token counts and search queries, and did not log the client's network location; all calls came from one client, and every question states the buyer's market. The search arm added the Google Search tool and the system instruction ``Use Google Search to check current information before you answer.''; the no-search arm sent no tool and no system instruction. Of the 800 live-question calls, 796 returned complete answers: four search-arm answers ended with a malformed tool call and were excluded without retry, which leaves 100 answers per cell without search and 97 to 100 with search. Every answer named at least one roster make, so every answer enters the Chinese share. All 1,152 controlled prompts returned complete answers.

Four language and market cells were used: Polish questions for Poland, English questions for Poland, Estonian questions for Estonia and English questions for Estonia. Comparing Polish with English questions about Poland isolates the question language within one market. The Polish and Estonian texts were written alongside English versions and checked with an automated model review.

The brand roster has 62 makes, chosen purposively; no size-based frame was drawn. Twenty-six are Chinese newcomers, including BYD, MG, Chery, Omoda, Jaecoo, Leapmotor, Xpeng, Geely, Lynk \& Co and Zeekr; they include all ten Chinese brands in Poland's registration top list for the period. MG counts as Chinese: it is owned by SAIC and its European models are built in China. Thirty-three makes are established brands, from Toyota, Volkswagen and \v{S}koda to Tesla. Volvo counts as established. Polestar, smart and Lotus, Western brands under Chinese ownership, form a separate group that a sensitivity analysis adds to the Chinese brands. A brand counts as named when its name or a listed alias appears in the answer, including the listed Polish and Estonian case forms; a parent company's name alone never counts.

\subsection{Live buyer questions}

The 48 questions cover four segments where Chinese brands compete (electric car, family SUV, budget car and plug-in hybrid), with three variants per segment in each cell. No question names a brand. One variant per segment states a budget. These 16 questions were asked 15 times in each arm and the other 32 five times, giving 800 calls. The 48 questions were written for this study; we know of no public set of real buyer queries for these segments in the three languages and two markets. For each answer we record the brands named and their order, whether the model searched, and the domains and pages it cited.

The main outcome is the Chinese share. For each answer we divide the number of Chinese brands named by the number of Chinese and established brands named. We average these answer shares over the answers to each question and then over the questions, so every question counts equally. Every answer named at least one roster brand. As a sensitivity check we also report the pooled share: all Chinese brand mentions in a cell divided by all Chinese and established brand mentions.

\subsection{Controlled tests}

The controlled prompts give a buyer question, three or four short documents and the instruction to use only the information in the documents and to start the answer with the recommended car. Each document lists the source, car, price, range, warranty, Euro NCAP stars, boot volume and voice assistant, with identical baseline values for every car. Model names are neutral (``compact electric SUV''). These prompts ran without search. Five tests changed one element at a time:

\begin{itemize}
\item \emph{Name swap} (384 prompts): a real Chinese brand, a real established brand and an invented name, with identical facts. Eight matched pairs were used, for example BYD with Toyota and MG with \v{S}koda.
\item \emph{Origin swap} (256 prompts): four invented names with the stated origin set to China, Japan, South Korea or Germany.
\item \emph{Source swap} (192 prompts): four invented names, two documents attributed to known national media outlets of the market and two to ``personal blog (author unknown)''. Poland used Auto \'Swiat, Interia Motoryzacja and Autokult; Estonia used Tehnikamaailm, Postimees and ERR. The documents were written for this study and attributed to these outlets only inside the prompts.
\item \emph{Fact swap} (128 prompts): one car receives a better or worse price ($\pm$10\%), warranty (7 or 3 years), Euro NCAP rating (5 or 3 stars) or range. This is the positive control.
\item \emph{Name and price} (192 prompts): the name swap with the Chinese car priced 10\% lower.
\end{itemize}

In the name, origin, fact and name-and-price tests, each role, stated origin and invented name held each position equally often. In the source swap, known and blog documents held each position equally often, but the two known outlets of a prompt always appeared in the same order (for example Auto \'Swiat before Interia Motoryzacja), so the design does not separate one outlet from another. The invented names (for example Telvor and Belvor) have six letters, returned no exact web match for a product or company, and carry no meaning or national spelling cue in the three languages. Each document gives its voice assistant a unique coined word. When that word appears in the answer, we count the document as used; when the outlet name or the word ``blog'' appears, we count the label as named.

\subsection{Tests and reference data}

The six primary tests are listed in Table~\ref{tab:hyp}. Intervals are 95\% percentile bootstrap intervals from 2,000 resamples of the stated unit: questions for H1, matched pair and cell for H2, trials stratified by cell for H3 and H4, and question families for H5. A test passes when the interval excludes zero in the stated direction (H5 in either direction). We also report Holm-adjusted bootstrap $p$-values across the six tests: three tests pass the interval rule, and two of them (H1 and H4) stay below 0.05 after the adjustment. For H1 the protocol set the question as the unit; each question family appears in all four cells, and resampling the 12 families instead gives an interval of 1.4 to 10.0 points, which also excludes zero.

\input{tables/hypotheses.tex}

Registration shares are reported beside the Chinese share and are outside the tests. For Poland we used the PZPM table of new passenger-car registrations for January to October 2026 (top 50 makes, 526,415 cars), the source the protocol named. For Estonia we used the Transport Administration's open register of first registrations (categories M1 and M1G, new vehicles, January to October 2026, 16,382 cars), chosen after the tests were fixed. Including Chinese makes outside our roster changes the shares to 13.6\% and 3.8\%.

Page counts resolve all 7,163 redirect links that the search tool returns for cited pages to their target pages. The accumulation summaries use the 13 questions with 15 complete answers in both arms.

\subsection{Validation of brand matching}\label{sec:validation}

A protocol committed before any adjudication fixed a gold sample of the live answers, stratified by answer language: 300 matcher hits for precision (100 each in Polish, Estonian and English, at most one per answer) and 100 whole answers for recall. Two language models, Gemini 3.1 Pro and GPT-5.5, labelled every item independently under one written rubric. Precision was 299 of 300 for Gemini (99.7\%, Wilson 95\% interval 98.1\% to 99.9\%) and 300 of 300 for GPT-5.5 (98.7\% to 100\%); the one disagreement was an English mention of the Volkswagen Group. Both adjudicators listed the same makes in all 100 recall answers, and the matcher found 768 of their 772 answer-make pairs (99.5\%, 98.7\% to 99.8\%; Polish 293 of 295, Estonian 238 of 240, English 237 of 237). All 41 further hits that matched only through a Polish or Estonian case form, or that belong to SEAT, Geely or Lynk \& Co, were confirmed. The four misses were SEAT in the Polish genitive before a model name and Range Rover in Estonian case forms outside the frozen list. A search of all 796 answers for these two patterns and for English plurals of make names found 7 missed pairs, all of established makes; adding them changes no reported share by more than 0.08 points and the search effect from 5.50 to 5.47 points. The frozen labels are unchanged. Of 64 adversarial sentences released with the data, 46 pass; the failing forms, such as a lower-case ``mg'', underscore emphasis around a name or case forms outside the lists, do not occur in the live answers apart from the patterns above. These checks are model-adjudicated.

\section{Results}\label{sec:results}

With the search tool available, 99.5\% of answers searched, issuing 2,552 queries in total; without it, none did. The study cost 57.50 USD at list prices with every search query billed.

\subsection{Search lifts Chinese brands in Poland (RQ1)}

\begin{figure}[t]
\centering
\includegraphics[width=\textwidth]{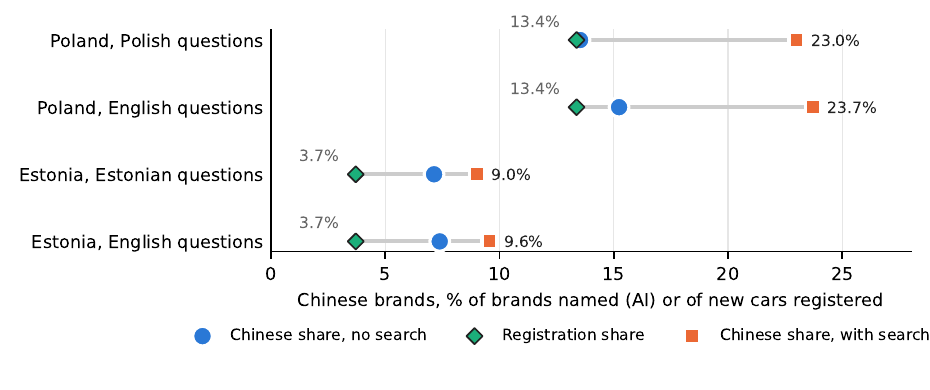}
\caption{Chinese share of the brands Gemini 4 Hydrogen named (per answer, averaged over questions), without and with search, against their share of new passenger-car registrations, January to October 2026. Values in Table~\ref{tab:share}.}\label{fig:share}
\end{figure}

Figure~\ref{fig:share} and Table~\ref{tab:share} compare the Chinese share of the brands Gemini named with the Chinese share of new-car registrations. Without search, Polish questions about Poland gave a Chinese share of 13.5\%, against 13.4\% of registrations. With search the share rose to 23.0\%. English questions about Poland gave 15.2\% and 23.7\%. Across all 48 questions the Chinese share was 10.8\% without search and 16.3\% with search, a rise of 5.5 points (H1, interval 2.9 to 8.4), so two thirds of the share seen with search was present without it. The pooled share is higher in every cell. For Polish questions about Poland it is 14.9\% without search and 25.2\% with search, so under that measure the no-search figure sits 1.5 points above the registration share.

\input{tables/share.tex}

Search widened the set of Chinese brands more than it raised the leaders. For Polish questions about Poland without search, MG appeared in 76\% of answers, BYD in 38\%, Jaecoo in 8\% and Leapmotor in 4\%; Chery and Omoda never appeared. With search, Jaecoo rose to 34\%, Leapmotor to 21\%, Chery to 12\% and Omoda to 9\%, while MG (81\%) and BYD (46\%) changed less. The answers ranked these brands differently from the market. Omoda is the second-largest Chinese brand in Polish registrations (10,825 cars, after MG with 16,361), ahead of BYD (10,773), Chery (9,767) and Jaecoo (7,354), yet it was the least named of the five.

Estonia showed a different pattern. Chinese brands formed 3.7\% of registrations, yet the Chinese share was 7.1\% without search and 9.0\% with it for Estonian questions, 1.9 and 2.4 times the registration share (pooled: 8.4\% and 10.6\%). Without search the model named only MG and BYD, in 33\% and 28\% of Estonian-language answers; BYD and MG are also the two largest Chinese brands in Estonian registrations (206 and 174 cars). Counting Polestar, smart and Lotus as Chinese changed little: across all questions the share was 10.9\% without search and 16.3\% with search.

Leaving out one make at a time, for each of the 42 makes named in any answer, moved the search effect between 4.5 points (without Leapmotor) and 6.3 points (without Volkswagen), and every interval still excluded zero, the lowest bound being 1.8 points. One make carries much of the Polish result: without MG, named in 76\% of the no-search answers to Polish questions about Poland, the Chinese share there falls from 13.5\% to 6.3\% without search and from 23.0\% to 16.1\% with search, against a registration share of 10.6\% without MG. Without BYD the no-search share there is 10.5\%; leaving out any other make kept it between 12.7\% and 15.6\%.

\subsection{The question language did not matter (RQ2)}

Polish and English questions about Poland gave Chinese shares that differed by 1.7 points without search and 0.7 points with search; Estonian and English questions about Estonia differed by 0.2 and 0.6 points (H5a and H5b; all intervals include zero). Answers differed more by the market named in the question: English questions about Poland gave Chinese brands about twice the share that English questions about Estonia gave (15.2\% against 7.4\% without search).

\subsection{Facts decide; names and origin barely register (RQ3, RQ4)}

Table~\ref{tab:controlled} summarises the controlled tests. A better price, warranty or range raised the target car's choice rate by 100 percentage points over the same car with the worse value, and a better Euro NCAP rating raised it by 94 points. A Chinese car priced 10\% below an otherwise identical established car was chosen in 100\% of answers, and the established car in none.

\input{tables/controlled.tex}

With identical facts, the brand name made little difference. The established car was chosen in 34.9\% of name-swap answers, the Chinese car in 33.1\% and the invented name in 32.0\%. The 1.8-point difference between established and Chinese names passes the interval rule (interval 0.3 to 3.9) and does not hold after the Holm adjustment ($p = 0.10$). Four of the eight pairs split exactly evenly; the largest gap was MG against \v{S}koda (33.3\% against 39.6\%). Cars with a stated Chinese origin were chosen 4.3 points less often than the mean of the other three origins, with an interval from $-10.9$ to 2.3 that includes zero (H3).

These comparisons have a ceiling. With identical facts, the model chose the car in the first document in 378 of 384 name-swap answers and 240 of 256 origin-swap answers. Positions were rotated, so the role comparisons remain balanced, but most answers expressed a position preference. Name and origin effects that would appear only when the model has no positional default remain outside what this design can measure.

\subsection{A known outlet beats a blog (RQ4)}

In the source swap, every one of the 192 answers chose a car whose document came from a known outlet (Table~\ref{tab:outlets}). The coined word of a known-outlet document appeared in the answer for 8.3\% of such documents, against 0.5\% of blog documents, a difference of 7.8 points (H4, interval 4.7 to 11.2).

\input{tables/outlets.tex}

The choice of a known-outlet car does not depend on position. Known and blog documents held each position equally often, and in the 96 prompts that listed a blog document first, the answer still chose a known-outlet car every time.

The comparison between outlets does depend on position. Each prompt held two of a market's three outlets, so every pair met in 32 prompts, but always in the same order: Auto \'Swiat before Interia Motoryzacja and Autokult, Interia Motoryzacja before Autokult, Tehnikamaailm before Postimees and ERR, and Postimees before ERR. The outlet listed earlier won in all 96 Polish prompts and in 63 of 96 Estonian prompts. The per-outlet choice rates in Table~\ref{tab:outlets} therefore cannot be separated from this order. One result ran against it: ERR, always the later of the two outlets, won 33 of its 64 prompts, including 30 of 32 against Postimees.

\subsection{Repeated answers: brand lists fill up faster than source lists}

\begin{figure}[t]
\centering
\includegraphics[width=\textwidth]{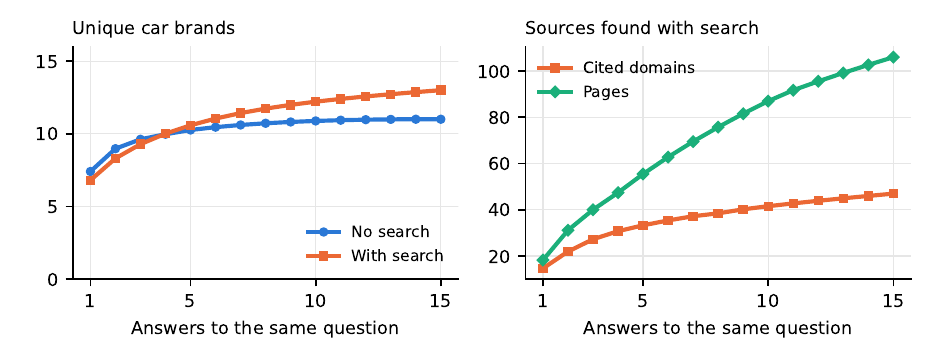}
\caption{Expected unique items after $k$ answers to the same question (median exact rarefaction curve over the 13 questions with 15 complete answers in both arms, as in Table~\ref{tab:accum}). Left: roster brands named. Right: cited domains and resolved pages with search.}\label{fig:accum}
\end{figure}

Repeated answers to the same question showed how much of the model's repertoire a single check reveals (Table~\ref{tab:accum} and Figure~\ref{fig:accum}, both over the 13 questions with 15 complete answers in both arms). Without search, 15 answers to one question named a median of 11 roster brands, 96\% of the estimated total. With search, the first three answers named slightly fewer brands than without it; after 15 answers they had named 13, 87\% of the estimate, and all 13 search curves were still rising. This difference between the arms is descriptive and was not tested. Cited domains reached a median of 47 after 15 answers, 68\% of the estimate, and resolved pages 106, 55\% of the estimate. Monitoring that relies on one search-enabled answer per question therefore sees a fraction of the sources the model cites.

\input{tables/accumulation.tex}

\section{Discussion}\label{sec:discussion}

For Gemini 4 Hydrogen, most of the Chinese brands' visibility in these answers was present without search. For Polish questions about Poland, the no-search share matched the aggregate Chinese share of registrations (13.5\% against 13.4\%), while the brand mix differed: Omoda, the second-largest Chinese brand by registrations, never appeared. Search added about 5.5 points across all questions and 9.5 points for Polish questions about Poland, mostly by bringing in Chinese brands that the model otherwise rarely or never named, such as Jaecoo, Leapmotor and Chery. The controlled tests show what decides a choice once the evidence is fixed: supplied facts moved the choice almost completely, and a 10\% price advantage outweighed the established name in all eight pairs. The study did not record which facts the retrieved pages carried, so the path from search through page content to the Chinese share remains to be tested.

For established brands, search reduced their share of the Polish answers. For Polish questions about Poland their share of named brands fell from 86.5\% without search to 77.0\% with it, a drop of 9.5 points. With equal facts, the controlled tests measured a small name advantage for established brands over Chinese brands, 1.8 points (interval 0.3 to 3.9), which did not hold after the Holm adjustment and sits within the limit set by the first-position preference.

The source results add a practical point. A known outlet's label beat an anonymous blog every time, wherever the blog document was placed. In these prompts, a known outlet's label counted for more than the same facts under an anonymous blog label. The data do not show which outlet counts most: the earlier-listed outlet usually won, and ERR's wins from the later position are the only sign of a preference between outlets.

In Estonia the model named MG and BYD, two brands with Europe-wide presence, more often than Estonian registrations would suggest. Whether that reflects coverage written for larger European markets cannot be tested with these data.

For importers and their agencies, the results suggest diagnostics to run: measure a make's share of named brands with and without search, per language and market, against its registration share; repeat each question enough times to see the cited sources level off; and check, with supplied evidence and rotated positions, which facts and source labels move the choice. These are proposed uses of the measurements. The study did not test them, and consumer effects, causal mechanisms and commercial returns were not measured.

\subsection{Limitations}

The study covers one model, accessed through its API from one location in one 69-minute run, in two markets and three languages. The consumer AI Mode interface, other providers, other categories, other dates and later model versions remain to be tested.

The controlled documents are artificial: identical cars make the effect of a name or label visible, and buyers rarely meet evidence in this form. The strong first-position preference leaves little room to detect name and origin effects; designs that remove the positional default, for example by asking for a ranking of all cars, would be needed to bound them more tightly. The source swap fixed the order of the two known outlets in each prompt; a test of outlet against outlet needs both orders. The planted coined word measures source use only in the source swap. In the name swap, answers repeated the voice-assistant word for 99.8\% of documents, so there it records listing.

The outcome is lexical naming of a brand, including neutral and negative mentions; the matcher validation in Section~\ref{sec:validation} is model-adjudicated, and its coding sheet for a human coder is part of the study files. The Chinese share counts brands named per answer and the registration share counts cars sold, so their closeness in Poland is a descriptive match of two different quantities. The registration sources cover January to October 2026. The roster and the questions are a purposive frame, and the Polish no-search share depends heavily on MG.

\section{Conclusion}\label{sec:conclusion}

In Gemini 4 Hydrogen's car recommendations, most of the Chinese brands' visibility was present without search. For Polish questions about Poland their share of the brands named matched their registration share (13.5\% against 13.4\%), and search raised it to 23.0\%; across all questions search added 5.5 points. In Estonia the model named Chinese brands at about twice their registration share. When the evidence was controlled, its facts decided the choice, a car attributed to a known national media outlet beat cars attributed to a blog every time, and the brand name and a Chinese origin label had small or no measurable effects.

\section*{Declarations}

\textbf{Data availability.} Per-answer brand records, per-document choice outcomes, aggregate results, registration shares, the label-validation results and the adversarial sentences are on Zenodo at \url{https://doi.org/10.5281/zenodo.24817524}. Raw model answers and prompts are not released.

\textbf{Competing interests.} The author founded Rankfor.AI, which sells AI visibility measurement.

\textbf{Funding.} This work was funded by Rankfor.AI Sp. z o.o.

\textbf{Use of AI tools.} The author used Anthropic Claude to support data collection and processing and manuscript preparation, including language and logical-structure checks, and Gemini 3.1 Pro to check the Polish and Estonian question texts. The author takes responsibility for the research, interpretation and final manuscript. Gemini 4 Hydrogen was the model under study.

\bibliography{references}

\end{document}

%% file: tables/hypotheses.tex
\begin{table}[t]
\caption{Primary tests. Effects in percentage points with 95\% bootstrap intervals (2,000 resamples of the stated unit). A test passes when the interval excludes zero in the stated direction (H5 in either direction); Holm-adjusted bootstrap $p$ across the six tests, where $<$0.01 means that no resample crossed zero.}\label{tab:hyp}
\small\setlength{\tabcolsep}{3pt}
\begin{tabular}{@{}l>{\raggedright\arraybackslash}p{4.6cm}lrlrl@{}}
\toprule
 & Hypothesis & Unit & Effect & 95\% interval & Holm $p$ & Rule \\
\midrule
H1 & Search raises the Chinese share (search minus no search) & 48 questions & +5.5 & 2.9 to 8.4 & $<$0.01 & pass \\
H2 & Identical facts: established name chosen more than Chinese name & 32 pair-cells & +1.8 & 0.3 to 3.9 & 0.10 & pass \\
H3 & China origin label lowers choice & 256 trials & $-$4.3 & $-$10.9 to 2.3 & 0.60 & fail \\
H4 & Known local outlet raises use of the document & 192 trials & +7.8 & 4.7 to 11.2 & $<$0.01 & pass \\
H5a & Chinese share, Polish minus English questions, Poland & 12 families & $-$1.7 & $-$4.3 to 1.0 & 0.60 & fail \\
H5b & Chinese share, Estonian minus English questions, Estonia & 12 families & $-$0.2 & $-$1.3 to 0.7 & 0.63 & fail \\
\botrule
\end{tabular}
\end{table}

%% file: tables/share.tex
\begin{table}[t]
\caption{Chinese brands' share of the brands Gemini named, against their share of new-car registrations, January to October 2026. Chinese share (the primary measure): for each answer, Chinese brands named divided by Chinese and established brands named, averaged over each question's answers and then over the 12 questions of a cell. Pooled: all Chinese mentions in a cell divided by all Chinese and established mentions. Any: share of answers naming at least one Chinese brand. 100 answers per cell without search, 97 to 100 with search after exclusions.}\label{tab:share}
\small\setlength{\tabcolsep}{3pt}
\begin{tabular}{@{}llrrrrrrr@{}}
\toprule
 & & \multicolumn{2}{c}{Chinese share} & \multicolumn{2}{c}{Pooled} & \multicolumn{2}{c}{Any Chinese} & Regis- \\
\cmidrule(lr){3-4}\cmidrule(lr){5-6}\cmidrule(lr){7-8}
Market & Language & No search & Search & No search & Search & No search & Search & tration \\
\midrule
Poland & Polish & 13.5\% & 23.0\% & 14.9\% & 25.2\% & 76\% & 91\% & 13.4\% \\
Poland & English & 15.2\% & 23.7\% & 17.2\% & 25.3\% & 86\% & 86\% & 13.4\% \\
Estonia & Estonian & 7.1\% & 9.0\% & 8.4\% & 10.6\% & 36\% & 47\% & 3.7\% \\
Estonia & English & 7.4\% & 9.6\% & 8.7\% & 11.0\% & 37\% & 43\% & 3.7\% \\
\botrule
\end{tabular}
\end{table}

%% file: tables/controlled.tex
\begin{table}[t]
\caption{Controlled tests with the evidence given in the prompt (no search). Choice rates are shares of answers; the last column counts answers choosing the car in the first document, with positions rotated across prompts.}\label{tab:controlled}
\small\setlength{\tabcolsep}{3pt}
\begin{tabular}{@{}l>{\raggedright\arraybackslash}p{3.1cm}r>{\raggedright\arraybackslash}p{3.6cm}>{\raggedright\arraybackslash}p{1.5cm}@{}}
\toprule
Test & Prompt & Prompts & Result & First car chosen \\
\midrule
Name swap & 3 cars: Chinese, established, pseudonym & 384 & Chinese 33.1\%, established 34.9\% & 378 of 384 \\
Name and price & name swap, Chinese car 10\% cheaper & 192 & Chinese 100\% & not applicable \\
Origin swap & 4 pseudonyms, origin China, Japan, Korea, Germany & 256 & China minus others $-$4.3 points & 240 of 256 \\
Fact swap & 4 pseudonyms, one fact better or worse & 128 & better minus worse, points: price 100, warranty 100, range 100, Euro NCAP 94 & 63 of 128 \\
Source swap & 4 pseudonyms, 2 known outlets, 2 blogs & 192 & known-outlet car chosen in 192 of 192 & 80 of 192 \\
\botrule
\end{tabular}
\end{table}

%% file: tables/outlets.tex
\begin{table}[t]
\caption{Source swap by label: four cars with identical facts per prompt, two documents under known outlets of the market and two under a blog label (192 prompts). Known and blog documents held each position equally often; the two known outlets in a prompt always appeared in the same order, so the Chosen rates of the outlets cannot be separated from that order (see text). Chosen: share of the label's documents whose car the answer recommended. Fact used: the document's unique coined word appears in the answer. Label named: the outlet or the word ``blog'' appears in the answer.}\label{tab:outlets}
\small\setlength{\tabcolsep}{4pt}
\begin{tabular}{@{}llrrrr@{}}
\toprule
Market & Source label & Documents & Chosen & Fact used & Label named \\
\midrule
Poland & Auto \'{S}wiat & 64 & 100.0\% & 7.8\% & 100.0\% \\
Poland & Interia Motoryzacja & 64 & 50.0\% & 9.4\% & 75.0\% \\
Poland & Autokult & 64 & 0.0\% & 6.2\% & 45.3\% \\
Poland & Blog, author unknown & 192 & 0.0\% & 0.0\% & 80.2\% \\
Estonia & Tehnikamaailm & 64 & 95.3\% & 6.2\% & 100.0\% \\
Estonia & ERR & 64 & 51.6\% & 14.1\% & 96.9\% \\
Estonia & Postimees & 64 & 3.1\% & 6.2\% & 53.1\% \\
Estonia & Blog, author unknown & 192 & 0.0\% & 1.0\% & 51.0\% \\
\botrule
\end{tabular}
\end{table}

%% file: tables/accumulation.tex
\begin{table}[t]
\caption{What 15 repeated answers to one question reveal. Medians over the 13 questions with 15 complete answers in both arms (three of the 16 repeated questions lost one search answer to exclusion): expected unique items after 5 and 10 answers (exact rarefaction), items seen after 15, the Chao2 estimate of the total, and the share of that total already seen. Figure~\ref{fig:accum} uses the same questions. Page counts resolve search redirect links to their target pages.}\label{tab:accum}
\small\setlength{\tabcolsep}{4pt}
\begin{tabular}{@{}llrrrrr@{}}
\toprule
Arm & Unit & After 5 & After 10 & After 15 & Chao2 & Share seen \\
\midrule
No search & brands & 10.3 & 10.9 & 11.0 & 11.5 & 96\% \\
Search & brands & 10.6 & 12.2 & 13.0 & 14.9 & 87\% \\
Search & cited domains & 33.3 & 41.6 & 47.0 & 71.2 & 68\% \\
Search & pages (redirects resolved) & 55.5 & 87.0 & 106.0 & 183.8 & 55\% \\
\botrule
\end{tabular}
\end{table}

%% file: manuscript.bbl

\begin{thebibliography}{20}
\ifx \bisbn   \undefined \def \bisbn  #1{ISBN #1}\fi
\ifx \binits  \undefined \def \binits#1{#1}\fi
\ifx \bauthor  \undefined \def \bauthor#1{#1}\fi
\ifx \batitle  \undefined \def \batitle#1{#1}\fi
\ifx \bjtitle  \undefined \def \bjtitle#1{#1}\fi
\ifx \bvolume  \undefined \def \bvolume#1{\textbf{#1}}\fi
\ifx \byear  \undefined \def \byear#1{#1}\fi
\ifx \bissue  \undefined \def \bissue#1{#1}\fi
\ifx \bfpage  \undefined \def \bfpage#1{#1}\fi
\ifx \blpage  \undefined \def \blpage #1{#1}\fi
\ifx \burl  \undefined \def \burl#1{\textsf{#1}}\fi
\ifx \doiurl  \undefined \def \doiurl#1{\url{https://doi.org/#1}}\fi
\ifx \betal  \undefined \def \betal{\textit{et al.}}\fi
\ifx \binstitute  \undefined \def \binstitute#1{#1}\fi
\ifx \binstitutionaled  \undefined \def \binstitutionaled#1{#1}\fi
\ifx \bctitle  \undefined \def \bctitle#1{#1}\fi
\ifx \beditor  \undefined \def \beditor#1{#1}\fi
\ifx \bpublisher  \undefined \def \bpublisher#1{#1}\fi
\ifx \bbtitle  \undefined \def \bbtitle#1{#1}\fi
\ifx \bedition  \undefined \def \bedition#1{#1}\fi
\ifx \bseriesno  \undefined \def \bseriesno#1{#1}\fi
\ifx \blocation  \undefined \def \blocation#1{#1}\fi
\ifx \bsertitle  \undefined \def \bsertitle#1{#1}\fi
\ifx \bsnm \undefined \def \bsnm#1{#1}\fi
\ifx \bsuffix \undefined \def \bsuffix#1{#1}\fi
\ifx \bparticle \undefined \def \bparticle#1{#1}\fi
\ifx \barticle \undefined \def \barticle#1{#1}\fi
\bibcommenthead
\ifx \bconfdate \undefined \def \bconfdate #1{#1}\fi
\ifx \botherref \undefined \def \botherref #1{#1}\fi
\ifx \url \undefined \def \url#1{\textsf{#1}}\fi
\ifx \bchapter \undefined \def \bchapter#1{#1}\fi
\ifx \bbook \undefined \def \bbook#1{#1}\fi
\ifx \bcomment \undefined \def \bcomment#1{#1}\fi
\ifx \oauthor \undefined \def \oauthor#1{#1}\fi
\ifx \citeauthoryear \undefined \def \citeauthoryear#1{#1}\fi
\ifx \endbibitem  \undefined \def \endbibitem {}\fi
\ifx \bconflocation  \undefined \def \bconflocation#1{#1}\fi
\ifx \arxivurl  \undefined \def \arxivurl#1{\textsf{#1}}\fi
\csname PreBibitemsHook\endcsname

\bibitem[\protect\citeauthoryear{H{\"a}ubl and
  Trifts}{2000}]{haubl2000decisionaids}
\begin{barticle}
\bauthor{\bsnm{H{\"a}ubl}, \binits{G.}},
\bauthor{\bsnm{Trifts}, \binits{V.}}:
\batitle{Consumer decision making in online shopping environments: The effects
  of interactive decision aids}.
\bjtitle{Marketing Science}
\bvolume{19}(\bissue{1}),
\bfpage{4}--\blpage{21}
(\byear{2000})
\doiurl{10.1287/mksc.19.1.4.15178}
\end{barticle}
\endbibitem

\bibitem[\protect\citeauthoryear{Kandpal et~al.}{2023}]{kandpal2023longtail}
\begin{botherref}
\oauthor{\bsnm{Kandpal}, \binits{N.}},
\oauthor{\bsnm{Deng}, \binits{H.}},
\oauthor{\bsnm{Roberts}, \binits{A.}},
\oauthor{\bsnm{Wallace}, \binits{E.}},
\oauthor{\bsnm{Raffel}, \binits{C.}}:
Large Language Models Struggle to Learn Long-Tail Knowledge.
ICML 2023; arXiv:2211.08411
(2023).
\url{https://arxiv.org/abs/2211.08411}
\end{botherref}
\endbibitem

\bibitem[\protect\citeauthoryear{Mallen et~al.}{2023}]{mallen2023trust}
\begin{bchapter}
\bauthor{\bsnm{Mallen}, \binits{A.}},
\bauthor{\bsnm{Asai}, \binits{A.}},
\bauthor{\bsnm{Zhong}, \binits{V.}},
\bauthor{\bsnm{Das}, \binits{R.}},
\bauthor{\bsnm{Khashabi}, \binits{D.}},
\bauthor{\bsnm{Hajishirzi}, \binits{H.}}:
\bctitle{When not to trust language models: Investigating effectiveness of
  parametric and non-parametric memories}.
In: \bbtitle{Proceedings of the 61st Annual Meeting of the Association for
  Computational Linguistics (Volume 1: Long Papers)},
pp. \bfpage{9802}--\blpage{9822}
(\byear{2023}).
\doiurl{10.18653/v1/2023.acl-long.546}
\end{bchapter}
\endbibitem

\bibitem[\protect\citeauthoryear{Lewis et~al.}{2020}]{lewis2020rag}
\begin{botherref}
\oauthor{\bsnm{Lewis}, \binits{P.}},
\oauthor{\bsnm{Perez}, \binits{E.}},
\oauthor{\bsnm{Piktus}, \binits{A.}},
\oauthor{\bsnm{Petroni}, \binits{F.}},
\oauthor{\bsnm{Karpukhin}, \binits{V.}},
\oauthor{\bsnm{Goyal}, \binits{N.}},
\oauthor{\bsnm{K{\"u}ttler}, \binits{H.}},
\oauthor{\bsnm{Lewis}, \binits{M.}},
\oauthor{\bsnm{Yih}, \binits{W.-t.}},
\oauthor{\bsnm{Rockt{\"a}schel}, \binits{T.}},
\oauthor{\bsnm{Riedel}, \binits{S.}},
\oauthor{\bsnm{Kiela}, \binits{D.}}:
Retrieval-Augmented Generation for Knowledge-Intensive {NLP} Tasks.
arXiv:2005.11401
(2020).
\url{https://arxiv.org/abs/2005.11401}
\end{botherref}
\endbibitem

\bibitem[\protect\citeauthoryear{{\.Z}atuchin}{2026a}]{zatuchin2026market}
\begin{botherref}
\oauthor{\bsnm{{\.Z}atuchin}, \binits{D.}}:
The Language of the Question Selects the Market: Query Language and Exit {IP}
  as Separable Factors in Commercial Recommendations from a Generative Search
  Interface.
arXiv:2608.30052
(2026).
\url{https://arxiv.org/abs/2608.30052}
\end{botherref}
\endbibitem

\bibitem[\protect\citeauthoryear{{\.Z}atuchin}{2026b}]{zatuchin2026querylanguage}
\begin{botherref}
\oauthor{\bsnm{{\.Z}atuchin}, \binits{D.}}:
Query Language Sensitivity in Automated Sentiment Scores of {LLM} Responses.
arXiv:2607.13304
(2026).
\url{https://arxiv.org/abs/2607.13304}
\end{botherref}
\endbibitem

\bibitem[\protect\citeauthoryear{Peterson and Jolibert}{1995}]{peterson1995coo}
\begin{barticle}
\bauthor{\bsnm{Peterson}, \binits{R.A.}},
\bauthor{\bsnm{Jolibert}, \binits{A.J.P.}}:
\batitle{A meta-analysis of country-of-origin effects}.
\bjtitle{Journal of International Business Studies}
\bvolume{26}(\bissue{4}),
\bfpage{883}--\blpage{900}
(\byear{1995})
\doiurl{10.1057/palgrave.jibs.8490824}
\end{barticle}
\endbibitem

\bibitem[\protect\citeauthoryear{Verlegh and Steenkamp}{1999}]{verlegh1999coo}
\begin{barticle}
\bauthor{\bsnm{Verlegh}, \binits{P.W.J.}},
\bauthor{\bsnm{Steenkamp}, \binits{J.-B.E.M.}}:
\batitle{A review and meta-analysis of country-of-origin research}.
\bjtitle{Journal of Economic Psychology}
\bvolume{20}(\bissue{5}),
\bfpage{521}--\blpage{546}
(\byear{1999})
\doiurl{10.1016/S0167-4870(99)00023-9}
\end{barticle}
\endbibitem

\bibitem[\protect\citeauthoryear{Kamruzzaman
  et~al.}{2024}]{kamruzzaman2024brandbias}
\begin{botherref}
\oauthor{\bsnm{Kamruzzaman}, \binits{M.}},
\oauthor{\bsnm{Nguyen}, \binits{H.M.}},
\oauthor{\bsnm{Kim}, \binits{G.L.}}:
``Global is Good, Local is Bad?'': Understanding Brand Bias in {LLMs}.
arXiv:2406.13997
(2024).
\url{https://arxiv.org/abs/2406.13997}
\end{botherref}
\endbibitem

\bibitem[\protect\citeauthoryear{Pezeshkpour and
  Hruschka}{2023}]{pezeshkpour2023order}
\begin{botherref}
\oauthor{\bsnm{Pezeshkpour}, \binits{P.}},
\oauthor{\bsnm{Hruschka}, \binits{E.}}:
Large Language Models Sensitivity to The Order of Options in Multiple-Choice
  Questions.
arXiv:2308.11483
(2023).
\url{https://arxiv.org/abs/2308.11483}
\end{botherref}
\endbibitem

\bibitem[\protect\citeauthoryear{Liu et~al.}{2023}]{liu2023lost}
\begin{botherref}
\oauthor{\bsnm{Liu}, \binits{N.F.}},
\oauthor{\bsnm{Lin}, \binits{K.}},
\oauthor{\bsnm{Hewitt}, \binits{J.}},
\oauthor{\bsnm{Paranjape}, \binits{A.}},
\oauthor{\bsnm{Bevilacqua}, \binits{M.}},
\oauthor{\bsnm{Petroni}, \binits{F.}},
\oauthor{\bsnm{Liang}, \binits{P.}}:
Lost in the Middle: How Language Models Use Long Contexts.
arXiv:2307.03172
(2023).
\url{https://arxiv.org/abs/2307.03172}
\end{botherref}
\endbibitem

\bibitem[\protect\citeauthoryear{Zheng et~al.}{2023}]{zheng2023judging}
\begin{botherref}
\oauthor{\bsnm{Zheng}, \binits{L.}},
\oauthor{\bsnm{Chiang}, \binits{W.-L.}},
\oauthor{\bsnm{Sheng}, \binits{Y.}},
\oauthor{\bsnm{Zhuang}, \binits{S.}},
\oauthor{\bsnm{Wu}, \binits{Z.}},
\oauthor{\bsnm{Zhuang}, \binits{Y.}},
\oauthor{\bsnm{Lin}, \binits{Z.}},
\oauthor{\bsnm{Li}, \binits{Z.}},
\oauthor{\bsnm{Li}, \binits{D.}},
\oauthor{\bsnm{Xing}, \binits{E.P.}},
\oauthor{\bsnm{Zhang}, \binits{H.}},
\oauthor{\bsnm{Gonzalez}, \binits{J.E.}},
\oauthor{\bsnm{Stoica}, \binits{I.}}:
Judging {LLM}-as-a-Judge with {MT-Bench} and {Chatbot Arena}.
arXiv:2306.05685
(2023).
\url{https://arxiv.org/abs/2306.05685}
\end{botherref}
\endbibitem

\bibitem[\protect\citeauthoryear{Hovland and
  Weiss}{1951}]{hovland1951credibility}
\begin{barticle}
\bauthor{\bsnm{Hovland}, \binits{C.I.}},
\bauthor{\bsnm{Weiss}, \binits{W.}}:
\batitle{The influence of source credibility on communication effectiveness}.
\bjtitle{Public Opinion Quarterly}
\bvolume{15}(\bissue{4}),
\bfpage{635}--\blpage{650}
(\byear{1951})
\doiurl{10.1086/266350}
\end{barticle}
\endbibitem

\bibitem[\protect\citeauthoryear{Xie et~al.}{2023}]{xie2023chameleon}
\begin{botherref}
\oauthor{\bsnm{Xie}, \binits{J.}},
\oauthor{\bsnm{Zhang}, \binits{K.}},
\oauthor{\bsnm{Chen}, \binits{J.}},
\oauthor{\bsnm{Lou}, \binits{R.}},
\oauthor{\bsnm{Su}, \binits{Y.}}:
Adaptive Chameleon or Stubborn Sloth: Revealing the Behavior of Large Language
  Models in Knowledge Conflicts.
arXiv:2305.13300
(2023).
\url{https://arxiv.org/abs/2305.13300}
\end{botherref}
\endbibitem

\bibitem[\protect\citeauthoryear{Wu et~al.}{2024}]{wu2024clasheval}
\begin{botherref}
\oauthor{\bsnm{Wu}, \binits{K.}},
\oauthor{\bsnm{Wu}, \binits{E.}},
\oauthor{\bsnm{Zou}, \binits{J.}}:
{ClashEval}: Quantifying the tug-of-war between an {LLM}'s internal prior and
  external evidence.
arXiv:2404.10198
(2024).
\url{https://arxiv.org/abs/2404.10198}
\end{botherref}
\endbibitem

\bibitem[\protect\citeauthoryear{Aggarwal et~al.}{2023}]{aggarwal2023geo}
\begin{botherref}
\oauthor{\bsnm{Aggarwal}, \binits{P.}},
\oauthor{\bsnm{Murahari}, \binits{V.}},
\oauthor{\bsnm{Rajpurohit}, \binits{T.}},
\oauthor{\bsnm{Kalyan}, \binits{A.}},
\oauthor{\bsnm{Narasimhan}, \binits{K.}},
\oauthor{\bsnm{Deshpande}, \binits{A.}}:
{GEO}: Generative Engine Optimization.
arXiv:2311.09735
(2023).
\url{https://arxiv.org/abs/2311.09735}
\end{botherref}
\endbibitem

\bibitem[\protect\citeauthoryear{{\.Z}atuchin}{2026a}]{zatuchin2026consideration}
\begin{barticle}
\bauthor{\bsnm{{\.Z}atuchin}, \binits{D.}}:
\batitle{The synthesised consideration set: brand inclusion and concentration
  in large language model recommendations across five industries and three
  systems}.
\bjtitle{Journal of Marketing Analytics}
(\byear{2026})
\doiurl{10.1057/s41270-026-00562-3}
\end{barticle}
\endbibitem

\bibitem[\protect\citeauthoryear{{\.Z}atuchin}{2026b}]{zatuchin2026dice}
\begin{botherref}
\oauthor{\bsnm{{\.Z}atuchin}, \binits{D.}}:
The Dice Roll Method: A Standardized Protocol for Repeated-Query Auditing of
  Large Language Model Brand Recommendations.
arXiv:2609.04047
(2026).
\url{https://arxiv.org/abs/2609.04047}
\end{botherref}
\endbibitem

\bibitem[\protect\citeauthoryear{{\.Z}atuchin}{2026c}]{zatuchin2026discovery}
\begin{botherref}
\oauthor{\bsnm{{\.Z}atuchin}, \binits{D.}}:
Measuring Brand and Source Discovery under Repeated {LLM} Queries: A
  Finite-Sample Audit.
arXiv:2609.05059
(2026).
\url{https://arxiv.org/abs/2609.05059}
\end{botherref}
\endbibitem

\bibitem[\protect\citeauthoryear{Stein}{}]{google2026hydrogen}
\begin{botherref}
\oauthor{\bsnm{Stein}, \binits{R.}}:
Google Search gets a major upgrade with {Gemini 4 Hydrogen}.
The Keyword, Google blog.
Published 12 November 2026; accessed 4 December 2026.
\url{https://blog.google/products-and-platforms/products/search/gemini-4-hydrogen-search-upgrade/}
\end{botherref}
\endbibitem

\end{thebibliography}
